\documentclass[11pt,a4paper]{article}
\usepackage[T1]{fontenc}
\usepackage{lmodern,amsmath,amssymb,amsthm,booktabs,array}
\usepackage[margin=1in]{geometry}
\usepackage[colorlinks=true,allcolors=blue]{hyperref}
\usepackage{xurl}
\hypersetup{pdftitle={The first failure of Christoffel attainment for Lyndon-factor minima},pdfauthor={Haobo Ma; Jamie Simpson; Wenlin Zhang},pdfsubject={Combinatorics on words}}

\newtheorem{theorem}{Theorem}
\newtheorem{lemma}[theorem]{Lemma}

\theoremstyle{definition}

\theoremstyle{remark}

\newcommand{\LF}{\mathcal L}
\title{The first failure of Christoffel attainment for Lyndon-factor minima}
\author{Haobo Ma\thanks{ChronoAI Pte Ltd, Singapore.} \and Jamie Simpson \and
Wenlin Zhang\thanks{National University of Singapore; ChronoAI Pte Ltd, Singapore.}}
\date{}
\begin{document}
\maketitle
\begin{abstract}
The first length at which no Christoffel word minimizes the number of
distinct nonempty Lyndon factors is $506$, even when the competing
Lyndon words may use any finite ordered alphabet. The exact minimum
at that length is $16$, whereas every Christoffel word has at least $17$.
The minimality proof combines a Fibonacci bound on alphabet size
with complete finite catalogues of words having at most fifteen Lyndon
factors. Let $U=\mathtt{aabaabab}$ and $V=\mathtt{aabab}$, and let
$G(a)=UUV$, $G(b)=UUVV$. We prove that $G$ preserves binary Lyndon
words and, for seeds containing both letters, increases their number of
distinct nonempty Lyndon factors by eight.
An exact enumeration of all $401\,426$ binary Lyndon seeds of lengths
$2$ through $22$ finds precisely one whose image has fewer such factors
than every Christoffel word of the same length. Extending the enumeration
through seed length $23$ gives the same unique seed.
\end{abstract}

\section{Main result}
We order $a<b$. A nonempty word $w$ is Lyndon when it is strictly smaller
in lexicographic order than every nonempty proper suffix (a proper prefix is lexicographically smaller than its
extensions). Let $\LF(w)$ be
its set of distinct nonempty Lyndon factors and put $D(w)=|\LF(w)|$.
Letters count as factors, as does the whole word when it is Lyndon.
For $0<p<n$ with $\gcd(p,n)=1$, write $c_{p,n}$ for the lower Christoffel
word whose letter at position $i$, starting at $0$, is $b$ precisely when
\[
\left\lfloor\frac{(i+1)p}{n}\right\rfloor-
\left\lfloor\frac{ip}{n}\right\rfloor=1.
\]
Set $C(n)=\min_{0<p<n,\,\gcd(p,n)=1}D(c_{p,n})$.
Open Problem 1 of Glen, Simpson and Smyth~\cite{gss} asks whether some
Christoffel word attains the minimum over all Lyndon words at each length.

Write $M(n)$ for the minimum of $D(w)$ over length-$n$ Lyndon words
on finite ordered alphabets, and $M_2(n)$ for the minimum over the
binary alphabet. The minimum defining $M(n)$ exists: every word of
length $n$ uses at most $n$ letters, and increasing relabelling of the
letters preserves every Lyndon comparison. Hence we may work over a
single ordered alphabet of $n$ letters.

\begin{theorem}[First failure]\label{thm:global}
For $2\le n\le 505$, $M(n)=M_2(n)=C(n)$.
At length $506$, $M(506)=M_2(506)=16$, whereas $C(506)=17$.
\end{theorem}

The theorem concerns attainment by \emph{some} Christoffel word at a
given length, not whether every Christoffel word is a minimizer. The
length-$506$ witness and its morphism appear in Section~\ref{sec:morphism};
Section~\ref{sec:minimality} proves that no earlier length separates the
two minima and rules out a smaller value at length $506$. The latter
proof uses exact finite enumerations.

\section{The witness morphism}\label{sec:morphism}
\begin{theorem}\label{thm:identity}
For every binary word $x$ containing both letters,
\[
 D(G(x))=D(x)+8,\qquad |G(x)|=21|x|_a+26|x|_b.
\]
More precisely, with disjoint union,
\[
 \LF(G(x))=G(\LF(x))\mathbin{\dot\cup}
 \{a,b,ab,aab,V,U,UV,UVV\}.
\]
If $x$ is Lyndon, so is $G(x)$. Consequently, for a binary Lyndon seed $x$
containing both letters,
\[
 D(G(x))<C(|G(x)|)
 \quad\Longleftrightarrow\quad
 D(x)+8<C(21|x|_a+26|x|_b).
\]
\end{theorem}

Define morphisms
\[
 L:a\mapsto a,\ b\mapsto ab,\qquad
 R:a\mapsto ab,\ b\mapsto b,\qquad
 E:a\mapsto aa,\ b\mapsto b.
\]
Composition acts from right to left.

\begin{lemma}\label{lem:lr}
If $z$ contains both letters, then
\[
 \LF(L(z))=\{b\}\mathbin{\dot\cup}L(\LF(z)),\qquad
 \LF(R(z))=\{a\}\mathbin{\dot\cup}R(\LF(z)).
\]
Both $L$ and $R$ preserve Lyndon words.
\end{lemma}
\begin{proof}
Both morphisms preserve and reflect strict lexicographic order on finite
words. For $R$ this follows at the first differing letter, since its two
images begin with different letters. For $L$, the first differing letters
give $a$ versus $ab$: the next image, if present on the former side,
begins with $a<b$, and if absent that side ends first. Prefix comparisons
are preserved as well.

Every binary Lyndon word of length at least two begins with $a$ and ends
with $b$. Each $a$ in an $L$-image starts a letter image, and each $b$
ends one. Thus every such factor of $L(z)$ is $L(t)$ for a factor $t$
of $z$. All suffixes of $L(t)$ starting with $a$ correspond to decoded
suffixes; suffixes starting with $b$ are larger. Order preservation and
reflection therefore show $L(t)$ is Lyndon exactly when $t$ is Lyndon.
The remaining factor $b$ is not a nonempty $L$-image.
For $R$, each $a$ starts an image and every $b$ ends one. The same
suffix argument applies, and the remaining factor is $a$.
These arguments also establish preservation for any nonletter Lyndon
word; letter images themselves are Lyndon. Injectivity and the stated
disjointness give an increase of one in each case.
\end{proof}

\begin{lemma}\label{lem:e}
Suppose $y$ contains $a$ and $b$, every $a$ is isolated and followed by
one or two $b$'s, and $abb$ occurs in $y$. Then
\[
 \LF(E(y))=\{a,b,ab,abb\}\mathbin{\dot\cup}
 \{E(t):t\in\LF(y),\ |t|\ge2\}.
\]
If such a $y$ is Lyndon, then $E(y)$ is Lyndon.
\end{lemma}
\begin{proof}
The morphism $E$ preserves and reflects lexicographic order because its
images begin with different letters. Consider a nonletter Lyndon factor
of $E(y)$. It starts with $a$ and ends with $b$. If its initial $a$ is
the first in a doubled pair, it has the form $E(t)$, aligned at both
ends. Boundary suffixes correspond to suffixes of $t$; any suffix starting
at the second $a$ of a pair starts with $ab$, which is larger than the
initial $aa$. Suffixes starting with $b$ are also larger. Thus this
aligned factor is Lyndon exactly when $t$ is Lyndon.

If instead the factor starts at the second $a$, it starts with $ab$.
It cannot contain another $aa$, since the suffix starting there would
be smaller. It is therefore $ab$ or $abb$. Both occur, as do the
single letters, because $abb$ occurs in $y$. The four displayed factors
are distinct and no image of a nonletter Lyndon factor starts with
anything other than $aa$. This proves the disjoint union and also the
preservation assertion for $E(y)$ itself.
\end{proof}

\begin{proof}[Proof of Theorem~\ref{thm:identity}]
Put $K=R\circ L$. Then $K(a)=ab$ and $K(b)=abb$, so $K(x)$ satisfies
Lemma~\ref{lem:e}. Lemma~\ref{lem:lr} gives $D(K(x))=D(x)+2$;
Lemma~\ref{lem:e} replaces the two letters by four factors and gives
$D(E(K(x)))=D(x)+4$. Finally put
$P=L\circ R\circ L\circ R$. Direct substitution gives $P(a)=U$,
$P(b)=V$, and hence
\[
 G=P\circ E\circ R\circ L.
\]
The four applications in $P$ add four further factors. Preservation
follows at each stage from the two lemmas. The image lengths are
$2\cdot8+5=21$ and $2\cdot8+2\cdot5=26$.
For the factor-set formula, the lemmas give
$\LF(K(x))=K(\LF(x))\mathbin{\dot\cup}\{a,b\}$ and hence
$\LF(E(K(x)))=E(K(\LF(x)))\mathbin{\dot\cup}\{a,b,ab,abb\}$.
The four elementary morphisms in $P$ contribute
$\{a,b,ab,aab\}$; applying $P$ to the other four fixed factors gives
$\{U,V,UV,UVV\}$. Their lengths are $1,1,2,3,5,8,13,18$,
whereas nonempty $G$-images have length at least $21$.
\end{proof}

\section{Seed classification}\label{sec:seeds}
\begin{theorem}\label{thm:finite}
Among all binary Lyndon words $x$ with $2\le |x|\le23$, precisely
\[
 v=\mathtt{ababbababbabbababbabb}
\]
satisfies $D(G(x))<C(|G(x)|)$. It has $|v|_a=8$, $|v|_b=13$,
$D(v)=8$, and
\[
 |G(v)|=506,\qquad D(G(v))=16,\qquad C(506)=17.
\]
In particular, the first separating length among images of binary
Lyndon seeds under $G$, with no bound on seed length, is $506$.
\end{theorem}
\begin{proof}[Exact enumeration and deduction]
For $n=2$ the unique slope gives $c_{1,2}=ab$ and $D(ab)=3$.
For $n>2$, given a canonical continued fraction $p/n=[0;q_1,\ldots,q_r]$ with
$q_r\ge2$, Theorem 8 of~\cite{gss} gives
\[
 D(c_{p,n})=1+\sum_{j=1}^{r}q_j.
\]
Indeed, splitting its final quotient into $q_r-1,1$ converts that
paper's sum $\sum d_i+3$ into the displayed formula. Euclid's
algorithm computes the quotient sum exactly, using integer arithmetic.

There is a short arithmetic certificate independent of the full seed
enumeration. Saari's Theorem 1~\cite{saari} implies
$|x|\le F_{D(x)}$: applying it with index $D(x)$ excludes any larger
length by its equality clause. Put $d(m)=\min\{j:F_j\ge m\}$.
A separating seed of length $m$ with $k$ letters $b$ must therefore
satisfy $C(21m+5k)\ge d(m)+9$.
Scanning all $253$ pairs $2\le m\le23$, $1\le k<m$, leaves just
\[
\begin{array}{c|rrr}
 (m,k)&(20,18)&(21,13)&(21,15)\\ \hline
 21m+5k&510&506&516\\
 C(21m+5k)&17&17&17
\end{array}
\]
Each surviving profile requires $D(x)\le8$.
For $(20,18)$ there are only two $a$'s, so a run of at least nine
$b$'s follows an $a$. The distinct Lyndon factors
$a,b,ab,ab^2,\ldots,ab^9$ give $D(x)\ge11$, a contradiction.
For length $21=F_8$, Saari's equality clause leaves the two binary
Fibonacci Lyndon words. Their $b$-counts are $8$ and $13$; explicitly,
they are $c_{8,21}$ and $c_{13,21}=v$. Thus $(21,15)$ is impossible
and $(21,13)$ gives exactly $v$.

The accompanying programs enumerate binary Lyndon seeds without
identifying a seed with its reversal or complement. The first computes
Lyndon factors directly in the images and stops counting only when
$C(|G(x)|)$ distinct factors have been found. The second enumerates
all binary strings, uses the defining strict-suffix test and applies
Theorem~\ref{thm:identity}. Both give the single seed displayed above.
The counts of seeds are independently checked against
\[
 \frac1m\sum_{d\mid m}\mu(d)\,2^{m/d},
\]
the number of primitive binary necklaces of length $m$. Each primitive
necklace has exactly one Lyndon representative, so this is the required
number of seeds. Complete per-length tables and both programs are in
the accompanying source package. There are $401\,426$ seeds through
length $22$, and $766\,148$ through length $23$.

The eight factors of $v$ are
\[
\begin{gathered}
 a,\ b,\ ab,\ abb,\ ababb,\ ababbabb,\\
 ababbababbabb,\ ababbababbabbababbabb.
\end{gathered}
\]
Theorem~\ref{thm:identity} gives $D(G(v))=16$. A separate defining-suffix
enumeration checks all factors of $G(v)$ and all $220$ eligible
Christoffel words of length $506$. Exactly $32$ numerators attain $17$;
one is $p=97$.

Every Lyndon seed of length at least $24$ contains both letters, so its
image length is at least $21\cdot24+5=509$. The finite classification
through length $23$ therefore excludes every shorter image, completing
the unbounded family-minimality assertion.
The two letter seeds do not separate either:
$D(G(a))=C(21)=8$, whereas $D(G(b))=10>C(26)=9$.
\end{proof}

\section{Proof of minimality}\label{sec:minimality}
Put $F_0=0$, $F_1=1$ and $F_{i+2}=F_{i+1}+F_i$.

\begin{lemma}\label{lem:alphabet}
If a Lyndon word uses exactly $k\ge2$ different letters and has $d$
distinct nonempty Lyndon factors, then its length is at most $F_{d-k+2}$.
\end{lemma}
\begin{proof}
List its Lyndon factors in nondecreasing order of length, with lengths
$\ell_1,\ldots,\ell_d$. The first $k$ lengths are one. Every nonletter
Lyndon word is the concatenation of two shorter Lyndon words
(Saari~\cite{saari}, Lemma 6). These are distinct: equality would make
their concatenation a proper power, which is not Lyndon. Both occur
earlier in the list, so $\ell_i\le\ell_{i-1}+\ell_{i-2}$ for $i>k$.
Induction gives $\ell_i\le F_{i-k+2}$ for $i\ge k$; at $i=k$ and
$i=k+1$ the bounds are $1$ and $2$. The whole word is the unique longest
factor and has length $\ell_d$.
\end{proof}

\paragraph{Complete finite catalogues.}
For a fixed alphabet and length limit $N$, start with all its letters.
At stage $d$ concatenate every ordered pair of previously retained
Lyndon words $u<v$ with $|uv|\le N$. Discard a pair when
$|\LF(u)\cup\LF(v)|\ge d$, and retain its concatenation exactly when
its factor count is $d$; duplicates are retained once.
This produces precisely all words of length at most $N$ having $d$
Lyndon factors. Indeed, $u<v$ implies that $uv$ is Lyndon
(Saari~\cite{saari}, Lemma 4(iii)). Conversely, a Lyndon word $w$
with $D(w)=d$ has a factorization $w=uv$ into two shorter Lyndon
words. Necessarily $u<v$: otherwise $w\ge v$, contrary to the suffix
characterization of Lyndon words. Each child has fewer than $d$
Lyndon factors because $w$ itself is absent from its factor set.
Moreover, $\LF(u)\cup\LF(v)\subseteq\LF(w)\setminus\{w\}$.
Thus neither the earlier-stage construction nor the pair filter can
omit $w$. This proves completeness by induction on $d$.

The binary catalogue with $N=506$ and $d\le15$ contains $71\,001$
words, including the two letters. The ternary catalogue with $N=350$
and $d\le15$ contains $387\,981$ words, including words on its
subalphabets. The numbers at each exact factor count are:
\[
\begin{array}{c|rrrrrrr}
d&1&2&3&4&5&6&7\\ \hline
\text{binary}&2&0&1&2&4&9&20\\
\text{ternary}&3&0&3&6&13&32&76
\end{array}
\]
\[
\begin{array}{c|rrrrrrrr}
d&8&9&10&11&12&13&14&15\\ \hline
\text{binary}&49&119&305&794&2126&5792&16133&45645\\
\text{ternary}&199&511&1382&3774&10577&30074&87211&254120
\end{array}
\]
One program counts Lyndon prefixes by their comparison periods. A
separate checker uses common-prefix lengths of suffixes, validates every
catalogued factor set, and checks closure under all concatenations that
could have at most fifteen factors. Both counters agree with the direct
strict-suffix definition on all $8190$ binary words through length $12$
and all $9840$ ternary words through length $8$. The supplementary
source includes the algorithms and exact commands, the tests for closure,
and a table of the minima at each length.

\begin{proof}[Proof of Theorem~\ref{thm:global}]
Euclid's quotient formula above gives $C(n)\le16$ for every
$2\le n\le505$. The complete binary catalogue contains no word of
these lengths with $D(w)<C(n)$ and no word of length $506$ at all.
Consequently, $M_2(n)=C(n)$ below $506$, and $M_2(506)\ge16$.
The word $G(v)$ gives equality at $506$.

For a smaller-length counterexample using $k\ge4$ letters,
Lemma~\ref{lem:alphabet} would imply
\[
n\le F_{D(w)-k+2}\le F_{C(n)-3}.
\]
Exact evaluation gives
$n>F_{C(n)-3}$ for every $2\le n\le505$, excluding these alphabets.
For $k=3$, the necessary inequality is $n\le F_{C(n)-2}$.
Its only solutions below $506$ and the ternary catalogue's exclusion
thresholds are:
\[
\begin{array}{rcc}
n&C(n)&\text{No ternary word with }D(w)\le\\ \hline
54&12&11\\
216&15&14\\
224&15&14\\
228&15&14\\
350&16&15
\end{array}
\]
All five exclusions are complete since these lengths are at most $350$
and the thresholds are at most $15$. Hence larger alphabets do not
give an earlier separation either.

Finally, at $n=506$ a word with $D(w)\le15$ and $k\ge3$ would have
length at most $F_{14}=377$, again impossible. The binary catalogue
excludes the remaining two-letter case. Thus $M(506)\ge16$, and
$G(v)$ attains that bound.
\end{proof}

\paragraph{Verification coverage.}
The identity in Theorem~\ref{thm:identity} and the alphabet bound have
written proofs, as does completeness of the catalogue construction. The seed classification and the finite premises in
Theorem~\ref{thm:global} are exact integer computations. The pinned Lean declaration
\texttt{D5.S1.Words.Complexity.}\allowbreak\texttt{LyndonFactorChristoffel}\allowbreak\texttt{MinimumRefutation.result}
in~\cite{lean} proves the failure of universal Christoffel attainment
using the length-$506$ separation; the morphism identity, the seed classification, the exact minimum,
and the first failing length are separate statements.

\paragraph{Acknowledgements.}
We thank W. F. Smyth for his suggestions on presenting and publishing
the result.

\paragraph{Declaration of AI use.}
In preparing this manuscript, Haobo Ma and Wenlin Zhang used AI tools (ChatGPT Pro, Codex and Claude) for literature
search, mathematical derivations, computation, drafting and checking. The written proofs can be checked by hand, and the
finite enumerations can be reproduced from the programs distributed as ancillary files with this article.

\end{document}